\documentclass[twocolumn,aps,prl,superscriptaddress,nofootinbib]{revtex4-2}
\usepackage{latexsym,amssymb,amsmath,epsfig,bm,psfrag}
\usepackage{color}
\usepackage[bookmarksnumbered,bookmarksopen,colorlinks,citecolor=red,linkcolor=blue]{hyperref}
\usepackage{graphicx}
\usepackage{times}
\usepackage{ulem,slashed}
\usepackage{soul}
\usepackage{subfiles}

\hypersetup{
    colorlinks=true,
    linkcolor=blue,
    filecolor=magenta,
    urlcolor=cyan,
    pdftitle={A constant-Knudsen-number hydrodynamic attractor in near-unitary cold atoms},
    bookmarks=true,
}

\graphicspath{{figs/}{./}}

\newcommand\E{\mathcal E}
\newcommand\Z{\mathcal Z}

\newcommand\Kn{{\text{Kn}}}

\newcommand{\Fig}[1]{Fig.~\ref{#1}}
\newcommand{\Eq}[1]{Eq.~(\ref{#1})}

\newcommand\be{\begin{equation}}
\newcommand\ee{\end{equation}}

\newcommand{\dd}{\mathrm{d}}

\newcommand{\Rhat}{\widehat R}
\newcommand{\Phat}{\widehat \Pi}
\newcommand{\Ceq}{C_{\mathrm{eq}}}
\newcommand{\taueff}{\hat\tau_{\sigma}}

\begin{document}

\title{Hydrodynamic attractor of constant Knudsen number
in ultracold atoms near unitarity}

\author{Li Yan}
\email{cliyan@fudan.edu.cn}
\affiliation{Institute of Modern Physics, Fudan University, Shanghai 200433, China}
\affiliation{Key Laboratory of Nuclear Physics and Ion-beam Application (MOE), Fudan University, Shanghai 200433, China}
\affiliation{Shanghai Research Center for Theoretical Nuclear Physics, National Natural Science Foundation of China and Fudan University, Shanghai 200438, China}

\begin{abstract}
We propose a protocol that allows a hydrodynamic attractor to be identified in 
a homogeneous Fermi gas near unitarity
without reconstructing the full dynamical trajectory.
Within a relaxation-time description, a bidirectional exponential ramp of the scattering length 
keeps the Knudsen number fixed during time evolution, 
yielding an exact fixed-point solution for the normalized bulk pressure. A family of stable fixed points defines the 
constant-Kn attractor, whose inverse is linear in Kn. Measurable through Tan's contact, the attractor predicts 
two complementary 
linear relations: between the inverse asymptotic plateau and Kn, and between the inverse 
effective relaxation time of the transient evolution and Kn. 
The simultaneous observation of both linearities would provide direct and stringent evidence for hydrodynamic attractor behavior in near-unitary cold atoms.
\end{abstract}
\maketitle

Hydrodynamics is a remarkably successful effective theory across a broad
range of energy and length scales. Conventionally, it applies to systems
close to local thermal equilibrium, where the separation of micro- and
macroscopic scales 
implies a small Knudsen number, $\Kn\ll 1$.
The rapid emergence of fluid-like
behavior in the quark-gluon plasma (QGP) produced in high-energy heavy-ion
collisions~\cite{Berges:2020fwq,Romatschke:2017ejr}, however, challenges this near-equilibrium
paradigm and has motivated extensive studies of out-of-equilibrium matter,
leading in particular to the concept of hydrodynamic attractors. Regarding
the early-stage expansion of QGP, which follows approximately a conformal
Bjorken flow, hydrodynamic attractors have been systematically analyzed in
weakly coupled kinetic theory, strongly coupled holographic systems, and
relativistic hydrodynamics~\cite{Heller:2015fva,Romatschke:2017vte,Kurkela:2019set}.

A direct and controlled observation of attractor behavior in heavy-ion collisions
remains experimentally challenging. Homogeneous cold
atomic gases, on the other hand, offer independently tunable interactions
and drive protocols~\cite{etde_21508670}. Near a Feshbach resonance, a time-dependent scattering
length $a(t)$ generates an effective isotropic expansion or compression,
even though the gas remains static and homogeneous~\cite{Fujii:2018aik}. At
unitarity, 
scale invariance implies a relation between pressure and energy
density, $p=2\E/3$, and a vanishing bulk viscosity~\cite{Son:2005tj,Nishida:2007pj}.
A finite 
inverse scattering length breaks this symmetry explicitly and couples the bulk
response to Tan's contact density $C$~\cite{Tan:2008,Braaten:2008}.

During an interaction ramp, energy conservation in a cold-atom gas is
governed by the dynamical sweep theorem. Since the contact is conjugate to
the inverse scattering length in the Hamiltonian, changing $a^{-1}$ performs work on the gas (unless specified, below and hereafter we take the natural unit with $\hbar=k_B=1$),
\begin{align}
 \dot{\E}=-\frac{C}{4\pi m}\partial_t a^{-1}\,.
 \label{eq:sweep}
\end{align}
The contact can be separated into an equilibrium part and a
nonequilibrium contribution from the bulk pressure,
$C=\Ceq+12\pi ma\,\Pi$, with $m$ the atom mass. Considering also the
expansion or compression rate as $V_a=3a\,\partial_t a^{-1}$~\cite{Fujii:2024yce}, the sweep
theorem then gives
\begin{align}
 \dot{\E}
 &=-\frac{\Ceq}{12\pi ma}V_a-\Pi V_a.
 \label{eq:coldenergy}
\end{align}
The first term is the energy input associated with the equilibrium contact,
whereas the second is the nonequilibrium correction induced by the bulk
pressure.

In contrast to the exact energy conservation above, the equation for $\Pi$
requires a constitutive approximation. In the linear response regime, 
deviation from the Navier--Stokes relation
$\Pi_{\rm NS}=-\zeta[a(t)]V_a$ can be retained via the simplest exponential
memory of the bulk-stress response. Equivalently, the response reduces to
the single-pole low-frequency Drude form, which gives rise to a relaxation
equation for the bulk pressure~\cite{Enss:2019ydh,Fujii:2020arb,Fujii:2024yce}
\begin{align}
 \tau_\zeta\dot\Pi+\Pi
 &=-\zeta[a(t)]V_a=\Pi_{\rm NS}.
 \label{eq:bulkdrude}
\end{align}
Here, $\zeta$ determines the instantaneous dissipative response, while a
finite bulk relaxation time $\tau_\zeta$ delays that response.
Eqs.~\eqref{eq:coldenergy} and \eqref{eq:bulkdrude} are the cold-atom
analogues of the relativistic M\"uller--Israel--Stewart equations with
respect to conformal Bjorken expansion~\cite{Heller:2015fva,Romatschke:2017ejr},
with the shear response replaced by the bulk response.


In Bjorken flow of the QGP, time evolution is intrinsically correlated with the 
inverse Knudsen number~\cite{Blaizot:2021cdv}. In cold atoms, certain interaction protocols, such 
as a power-law variation of the scattering length~\cite{Fujii:2024yce}, 
similarly link the Knudsen number to time evolution through 
$\Kn^{-1}\propto t/\tau_\zeta$. Consequently, the attractor trajectory 
connects the far-from-equilibrium regime at early times to local 
equilibrium at late times. While this connection is useful for understanding 
the rapid hydrodynamization of the QGP, it is not a generic feature 
of hydrodynamic attractors. Moreover, experimentally reconstructing 
the attractor in this formulation requires tracking the system over a broad 
dynamical range, making the early-time, far-from-equilibrium regime 
particularly challenging to resolve~\cite{Heller:2025yxm}.

In this Letter, we propose an alternative constant-$\Kn$ protocol, for which
the Knudsen number and time evolution are decoupled by design. Regarding the
expansion ramp and the compression ramp on the stable branch 
the evolution of the normalized bulk pressure at fixed
$\Kn$ converges to a time-independent fixed point as initial-state variations
decay. A collection of such fixed points, obtained in ramps with different
$\Kn$, directly maps out the hydrodynamic attractor as a function of $\Kn$.
The experiment thus requires the measurement of fixed points rather than a
reconstruction of the full evolution history. A constant-$\Kn$ attractor has
previously been discussed for an ultrarelativistic hard-sphere gas in
Bjorken flow, where density dilution and a fixed cross section compensate
each other
~\cite{Denicol:2019lio}.

\begin{figure}[t]
\centering
\includegraphics[width=.23\textwidth]{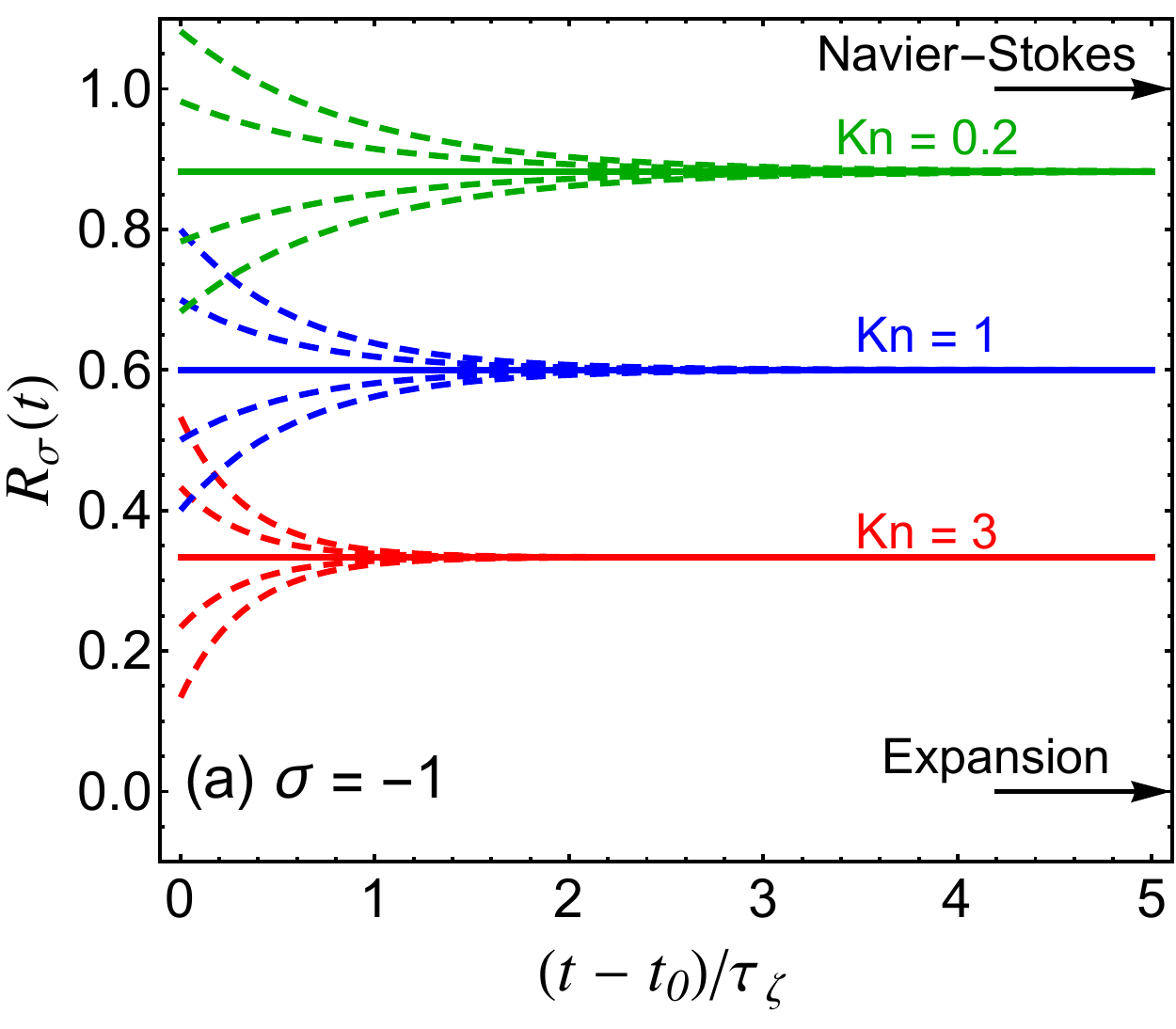}
\includegraphics[width=.23\textwidth]{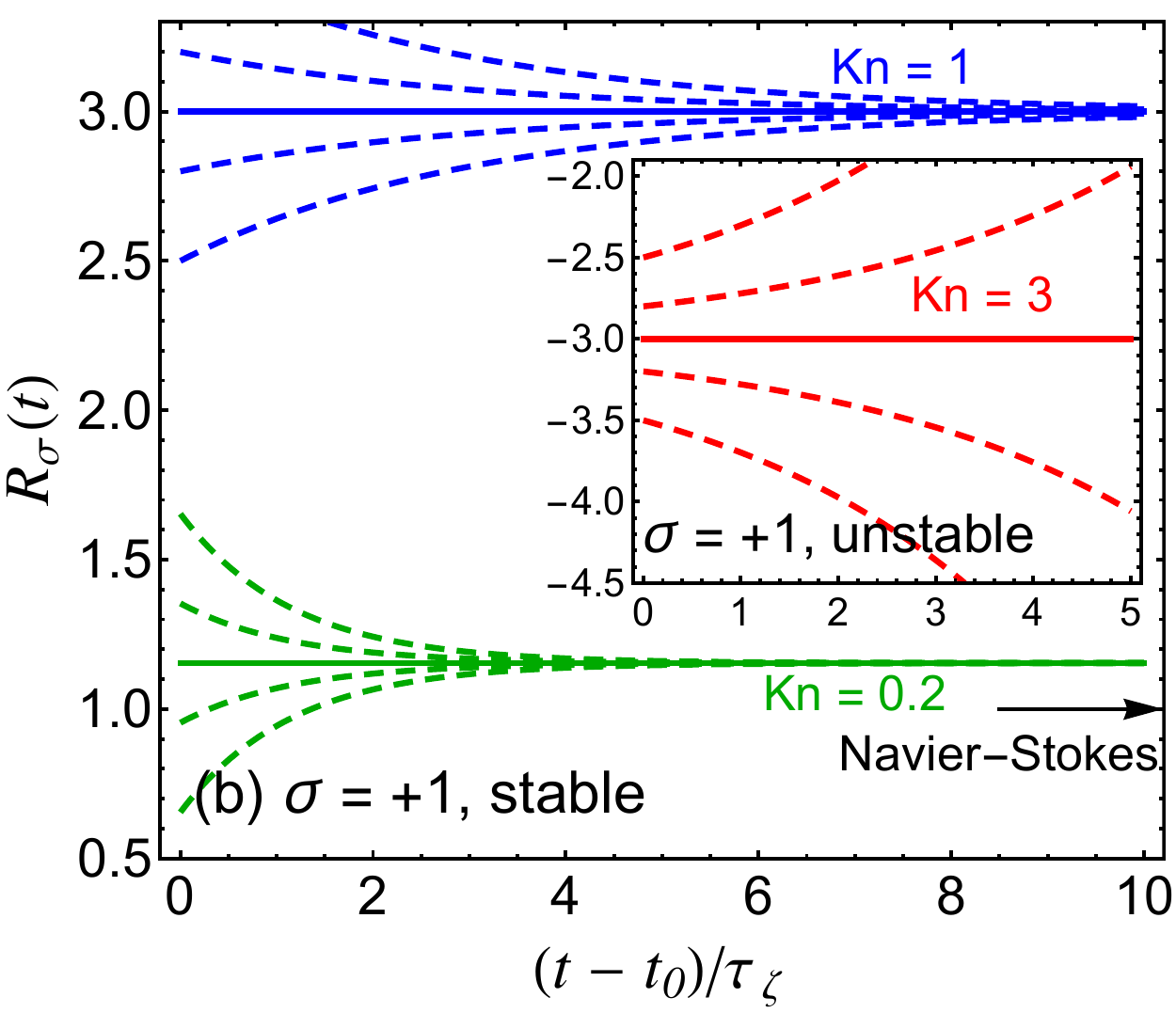}
\caption{Time evolution of the normalized bulk pressure for different initial
preparations. Solid lines indicate the fixed points and dashed lines contain
transients. While all the evolutions are attractive towards stable fixed points in the expansion ramp, 
in the compression ramp the evolution becomes repulsive when $\Kn>3/2$, suggesting unstable fixed point.
}
\label{fig:evolution}
\end{figure}

{\it Cold-atom gas of constant $\Kn$.} ---
In cold atoms, the externally controlled interaction ramp allows one to
balance expansion or compression against scattering and thereby maintain
$\Kn$ constant. In a homogeneous cold-atom gas near unitarity, a finite bulk
relaxation time leads to the corresponding Knudsen number
\begin{equation}
 \Kn(t)=\tau_\zeta(t)|V_a(t)|
 =3\tau_\zeta(t)\frac{|\dot a(t)|}{a(t)}\,,
 \label{eq:Kndef}
\end{equation}
which essentially compares the effects of collisions and the external drive. In the $\Kn\to0$ limit, collisions dominate over
the effective drive and 
the system remains 
by construction close to local equilibrium. 
The opposite limit, $\Kn \gg 1$, corresponds to an effective collisionless regime, where the effect of 
scatterings is overwhelmed by the external drive. 
Kn varies 
independently from the time evolution, for example from
$t/\tau_\zeta$. 

A constant Knudsen number requires $\dd\Kn/\dd t=0$. For
cold atoms of fixed temperature, $\tau_\zeta\sim \hbar/k_B T$ is
approximately constant~\cite{Enss:2019ydh}, the condition yields 
bidirectional solutions,
\begin{equation}
 a(t)=a_0e^{\sigma Ht}
 \quad\to\quad
 V_a = -3 \sigma H\,,
 \label{eq:drive}
\end{equation}
with $\sigma=+1$ and $-1$ indicating effective isotropic compression and
expansion, respectively, and $H>0$ characterizing the exponential ramp rate.
Accordingly, 
$\Kn=3H\tau_\zeta\propto H/T$. Taking further into
account the relation of bulk viscosity in a cold-atom gas near unitarity,
$\zeta[a(t)]\simeq\zeta^{(2)}a^{-2}$, with $\zeta^{(2)}$ a
constant~\cite{Dusling:2013sea,Fujii:2024yce}, one has
$\zeta[a(t)]=\zeta_0 e^{-2\sigma Ht}$ and
$\zeta_0=\zeta^{(2)}a_0^{-2}$. Correspondingly,
Eq.~\eqref{eq:bulkdrude} becomes
\begin{equation}
 \tau_\zeta\dot\Pi+\Pi=\Pi_{\rm NS}
 =3\sigma H\zeta_0 e^{-2\sigma Ht}.
 \label{eq:driven}
\end{equation}
As time evolves, dependence on initial conditions in the bulk pressure decays
exponentially with decay rate $\tau_\zeta^{-1}$, leaving a universal evolution
pattern that emerges at late times,
\begin{align}
\label{eq:Pievo}
\Pi(t)=\Phat(t)+[\Pi(t_i)-\Phat(t_i)]e^{-(t-t_i)/\tau_\zeta}.
\end{align}
Here, the universal asymptotic function is
\begin{align}
 \Phat(t)=\frac{3\sigma H\zeta_0}{1-\frac{2}{3}\sigma\Kn}
 e^{-2\sigma Ht},
 \label{eq:particular}
\end{align}
which only in the hydrodynamic limit, $\Kn\to0$, approaches the
Navier--Stokes form, $\Phat\to\Pi_{\rm NS}$.

\begin{figure}[t]
\centering
\includegraphics[width=.234\textwidth]{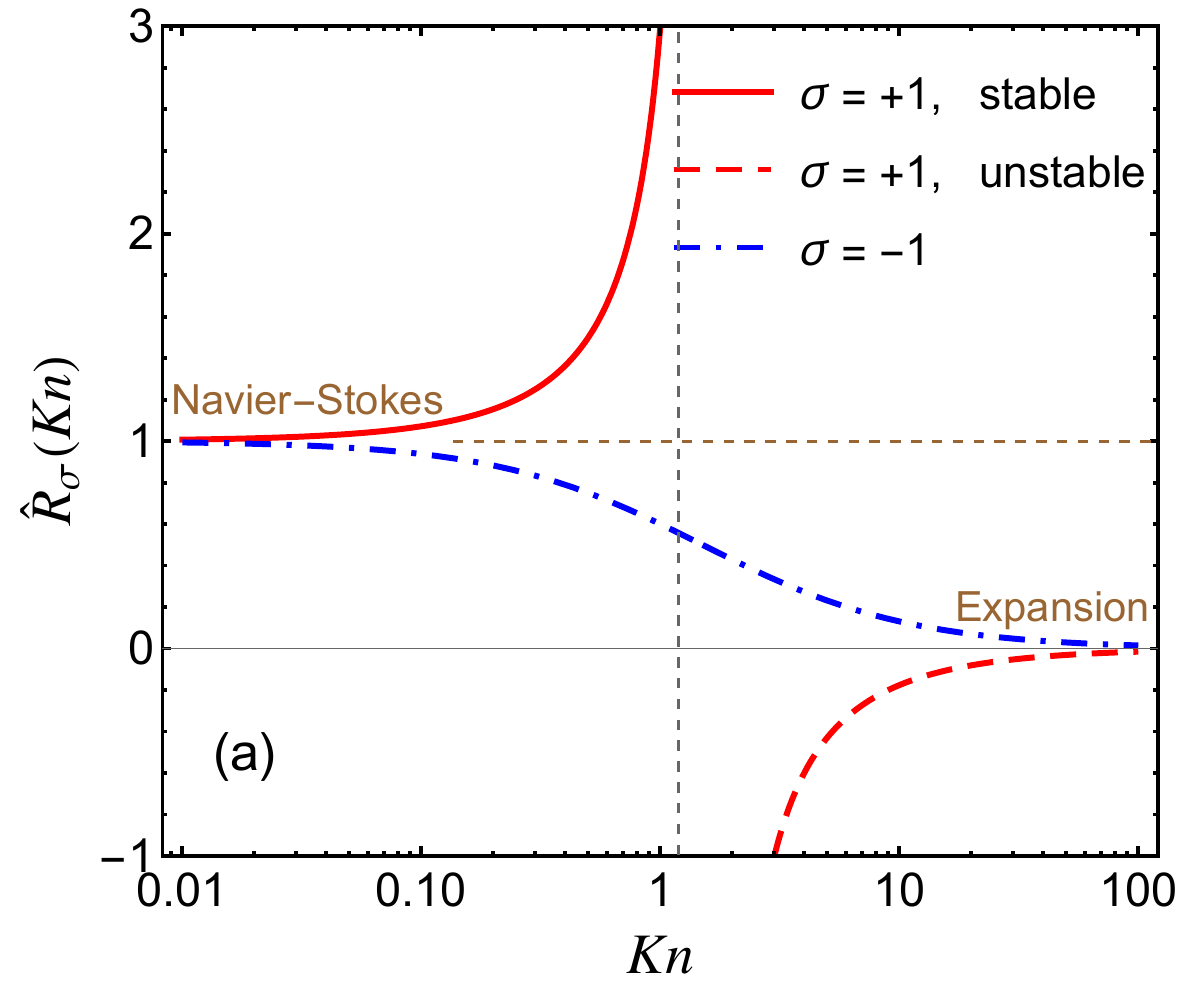}
\includegraphics[width=.234\textwidth]{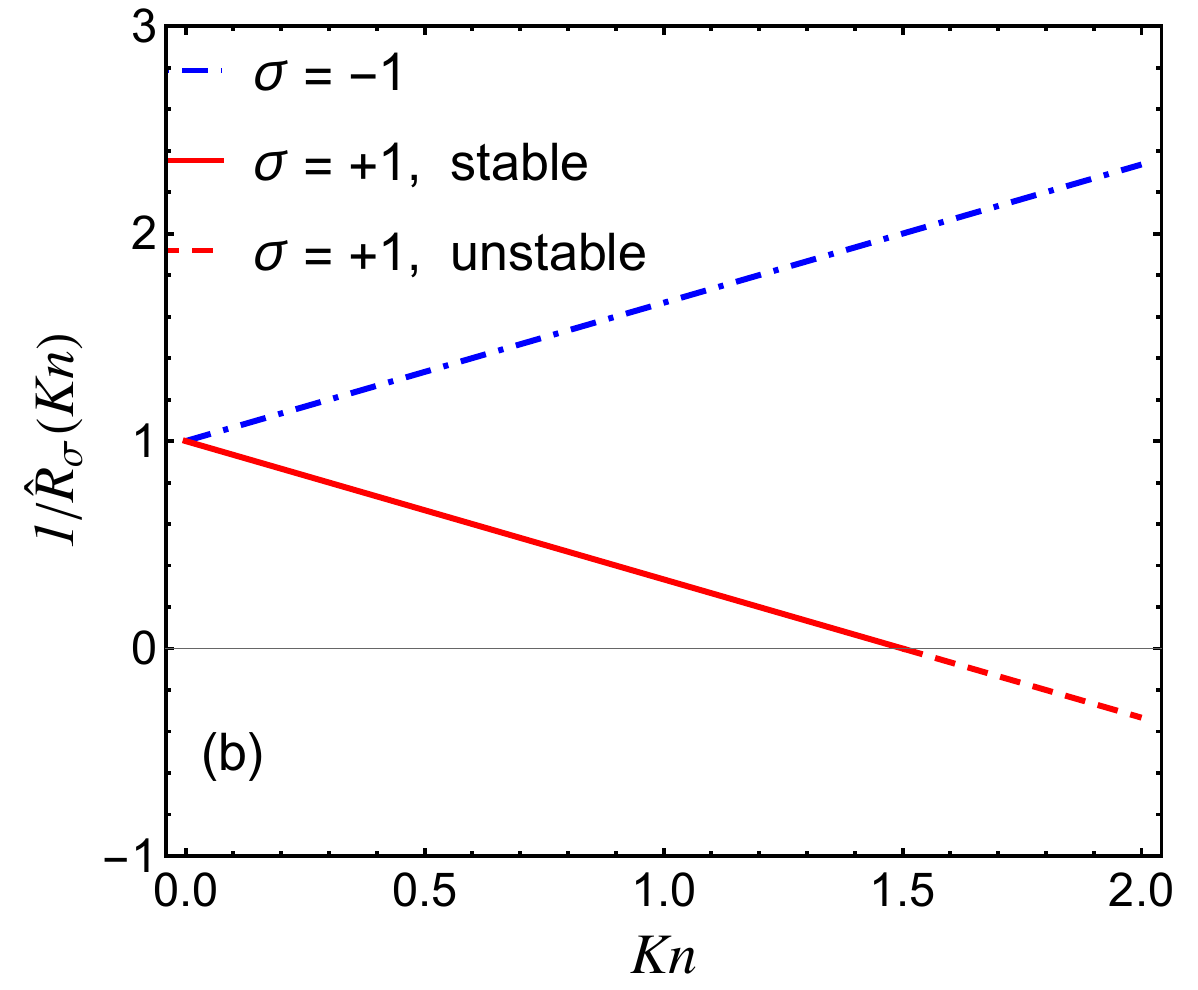}
\caption{Hydrodynamic attractor of constant $\Kn$ from fixed points of the
normalized bulk pressure. (a) The compression ramp gives a stable branch for
$\Kn<3/2$ and an unstable continuation beyond the pole. The expansion ramp
is stable throughout and approaches zero at large $\Kn$. Attractors from
both ramps interpolate between the near-equilibrium and far-from-equilibrium
limits. (b) The inverse attractors of both ramps are linear with opposite
slopes.}
\label{fig:attractor}
\end{figure}

{\it Constant-$\Kn$ attractor in cold atoms.} ---
In principle, $\Phat$ should not be recognized as the generic hydrodynamic
attractor, due to its mixed dependence on time and $\Kn$. 
On the other hand, 
the bulk
pressure normalized by its Navier--Stokes form,
\begin{equation}
 R_\sigma\equiv\frac{\Pi}{\Pi_{\rm NS}}
 =\frac{\Pi}{3\sigma H\zeta(t)}\,,
\end{equation}
can be introduced which
obeys an ODE from Eq.~\eqref{eq:driven},
\begin{equation}
 \tau_\zeta\dot R_\sigma+
 \left(1-2\sigma H\tau_\zeta\right)R_\sigma=1\,.
 \label{eq:Rflow}
\end{equation}
The normalized bulk pressure has the solution, 
\begin{align}
 R_\sigma(t)
 &=\Rhat_\sigma+
\left[R_\sigma(t_i)-\Rhat_\sigma\right]
 e^{-(t-t_i)/\taueff},
 \label{eq:Rsol}
\end{align}
with the Kn-dependent effective relaxation time 
\begin{align}
\label{eq:relax}
\hat \tau_\sigma \equiv \tau_\zeta \Rhat_\sigma(\Kn)
\end{align}
and the asymptotic fixed point solution, 
\begin{align}
 \Rhat_\sigma(\Kn)
 =\frac{1}{1-\frac23\sigma\Kn}
 =\sum_{n=0}^{\infty}\left(\frac23\sigma\Kn\right)^n,
 \quad |\Kn|<\frac{3}{2}.
 \label{eq:Rhat}
\end{align}
Whenever 
$\taueff>0$, the transient decays and the normalized
bulk pressure approaches $\Rhat_\sigma$ asymptotically, independently of its initial value.
This attractive evolution occurs in the expansion
ramp and the compression ramp with $\Kn<3/2$, with $\Rhat_\sigma$ being the 
stable fixed point.
For compression ramp with $\Kn>3/2$, however, 
initial perturbations around the fixed point $\Rhat_+$ grow.
Correspondingly, these fixed points given by $\Rhat_+$ are unstable.
The time evolution of the normalized bulk pressure is shown in \Fig{fig:evolution} for both ramps.

The collection of the stable fixed points
constitutes an attractor of the normalized bulk pressure as a function of
$\Kn$. 
For the compression ramp, especially, an unstable continuation of the attactor 
present for $\Kn>3/2$.
Similar to previous studies~\cite{Denicol:2019lio,Blaizot:2021cdv}, the constant-$\Kn$
attractor of the cold atoms admits a gradient expansion with a finite radius
of convergence, $|\Kn|<3/2$. This convergence is specific to the
constant-$\Kn$ case. In general, the hydrodynamic gradient expansion is
asymptotic and requires Borel resummation~\cite{Heller:2015fva,Romatschke:2017vte,Blaizot:2020gql}.
The series effectively extends the constitutive relation beyond local
equilibrium. Its leading term, $\Rhat_\sigma=1$, reproduces the
Navier--Stokes constitutive relation, while higher-order terms yield
successive finite-$\Kn$ corrections.

At finite $\Kn$, the fixed points on attractor describe stationary nonequilibrium
response rather than local thermal equilibrium. 
In this sense, they are non-thermal fixed points of the normalized bulk
response, which, however, should be distinguished from the more specific
notion of non-thermal fixed points associated with universal scaling
dynamics~\cite{Berges:2008wm,Erne_2018}. Only in the limit $\Kn\to0$ does
the response recover the Navier--Stokes hydrodynamic limit.

{\it Stable and unstable branches.} ---
Fig.~\ref{fig:attractor} (a) illustrates the constant-$\Kn$ attractor in cold
atoms as a function of $\Kn$. While attractors in both ramps approach the
Navier--Stokes limit with $\Rhat_\sigma=1$ when $\Kn\to0$, they are
qualitatively different at finite $\Kn$. For the expansion ramp, as $\Kn$
increases, the attractor smoothly interpolates between the Navier--Stokes
limit and the expansion-dominated limit with
$\Rhat_-(\Kn\to\infty)\to0$, with a crossover transition around $\Kn=3/2$.
This smooth interpolation reproduces the generic hydrodynamic attractor
behavior that has been discovered in Bjorken flow~\cite{Blaizot:2021cdv,Blaizot:2019scw}.

Accounting for the unstable continuation, 
the attractor in the compression ramp also interpolates the two limits,
yet with a singularity at $\Kn=\Kn_{\rm c}=3/2$ that separates the attractor
into two branches. Below $\Kn_{\rm c}$, one has the stable branch where
$\Rhat_+>0$ and the attractor gives rise to a stable fixed point that the
normalized bulk pressure evolves towards. The unstable branch 
above $\Kn_c$ stays negative and 
the corresponding fixed point is unstable. In principle, the unstable branch is not
experimentally accessible via the fixed-point values of the normalized bulk
pressure, but can be estimated via the effective relaxation time.

The stability property of the fixed point is encoded alternatively in
the effective beta function~\cite{Blaizot:2019scw}, which is deduced
from Eq.~\eqref{eq:Rsol} as
\begin{align}
\beta_\sigma(R_\sigma)\equiv \tau_\zeta \dot R_\sigma
 =1-\left(1-\frac{2}{3}\sigma \Kn\right) R_\sigma.
\label{eq:beta}
\end{align}
Because the beta function is linear in $R_\sigma$, the sign of the slope
$\partial \beta_\sigma/\partial R_\sigma=-1+\frac{2}{3}\sigma \Kn$ 
reveals the stability of the fixed point: a positive slope
signals an unstable fixed point, while a negative slope signals a
stable fixed point.

{\it Effective relaxation time, singularity, and non-equilibrium 
slowing down.} ---
The transients 
in the bulk pressure $\Pi(t)$ 
decay with a constant bulk relaxation time $\tau_\zeta$.
However, in terms of the evolution of the normalized bulk pressure
$R_\sigma(t)$, the decay of the non-hydrodynamic modes depends on the
effective relaxation time $\hat\tau_\sigma$, which is a function of $\Kn$.

As long as $\Rhat_\sigma>0$, the positive effective relaxation time captures
physically the time scale of non-hydrodynamic mode deacy. 
\Eq{eq:relax} can thus be recognized as the
nonequilibrium renormalization of the microscopic time scale of the cold-atom
system. Although the microscopic relaxation time $\tau_\zeta$ stays fixed by
atom scatterings at a constant temperature, the actual evolution time scale
in the system gets influenced by out-of-equilibrium
dynamics~\cite{Blaizot:2021cdv}. Similar effects have been addressed for the
effective shear viscosity in Bjorken flow~\cite{Romatschke:2017ejr}, and the
effective bulk viscosity in static cold atoms with a power-law
ramp~\cite{Fujii:2024yce}. It is particularly interesting to notice that in the
expansion-dominated regime, with $\Rhat_-\to0$, the effective relaxation time
tends to vanish.

For compression, the effective relaxation time grows without bound as $\Kn$
approaches $3/2$ from below. At the critical value $\Kn=3/2$,
Eq.~\eqref{eq:Rflow} simplifies to
\begin{equation}
 \tau_\zeta\dot R_+=1
 \quad\to\quad
 R_+(t)=R_+(t_i)+\frac{t-t_i}{\tau_\zeta}.
 \label{eq:critical}
\end{equation}
There is no fixed point at the critical value. Any initialization of
the normalized bulk pressure grows linearly in time. The divergence of the
effective relaxation time resembles the phenomenon of critical slowing
down in the vicinity of a critical point~\cite{Stephanov:2017ghc}, but originates from a
non-equilibrium singularity. Above the critical value,
$\hat\tau_+<0$ and initial deviations from the unstable fixed point grow
exponentially.

{\it Observational signatures.}--
The nonequilibrium bulk pressure can be extracted directly from a measurement
of Tan's contact~\cite{PhysRevLett.118.130405,doi:10.1126/science.1247425}. From
$C-\Ceq=12\pi ma\,\Pi$ and
$\Pi_{\rm NS}=3\sigma H\zeta^{(2)}a^{-2}$, we define the rescaled contact
signal
\begin{equation}
{\cal Z}_\sigma(t)\equiv \frac{a(t)}{36\pi m \sigma H \zeta^{(2)}}[C(t)-\Ceq(t)]
 =R_\sigma(t)\,,
 \label{eq:Z}
\end{equation}
so that the contact measurement identifies the normalized bulk response without
separately reconstructing $\Pi$ and $\Pi_{\rm NS}$. 
For the stable fixed points on $\Rhat_\sigma$, 
the rescaled contact at late times reaches a 
plateau,
${\cal Z}_\sigma^*= \Rhat_\sigma$. In particular,
the inverse of the plateau value is linear in $\Kn$,
$({\cal Z}_\sigma^*)^{-1}= \Rhat_\sigma^{-1}
=1-\frac{2}{3}\sigma\Kn$.
This linear dependence is a direct and
unambiguous signature of the constant-$\Kn$ hydrodynamic attractor within the
relaxation time description. As shown in Fig.~\ref{fig:attractor} (b),
inverse of $\Rhat_\sigma$ from the 
two ramp directions present as lines with opposite slopes, starting 
from unity at $\Kn=0$~\cite{note:zeta2}. 
For the expansion ramp, the inverse of the attractor 
remains
positive and grows linearly for all positive $\Kn$. For compression, the
stable branch terminates at $\Kn=3/2$. 

Instead of the asymptotic plateau values, information about the attractor can
be identified independently from the early-time
evolution of 
the transient in
${\cal Z}_\sigma$. In practice, the effective relaxation time can be obtained
from a semilogarithmic fit to the contact signal after subtracting its
long-time plateau, if it exists. Alternatively, the exponential transients in the contact
can be isolated by taking the difference between signals from two initial
preparations at the same ramp rate, 
e.g., $\Delta \Z_\sigma(t) = \Z_\sigma^{(1)}(t) - \Z_\sigma^{(2)}(t)$, 
which removes the common 
fixed-point contributions. The fixed-point value and the transient effective
relaxation time must satisfy the relation
$\hat\tau_\sigma=\tau_\zeta\Rhat_\sigma$, which
suggests 
a linear relation in the inverse of the effective relaxation time, 
$\hat\tau_\sigma^{-1}=\tau_\zeta^{-1}(1-\frac{2}{3}\sigma\Kn)$. 
This second linearity may
serve as a cross-check of the attractor signature.
Note that the measurement of effective relaxation time works even when initial 
transients grow exponentially, which detects the unstable continuation to the attractor
in the compression ramp.

{\it Summary and discussion.} ---
We have proposed a constant-$\Kn$ 
protocol for studying the
emergence of hydrodynamic attractor behavior in a homogeneous near-unitary
Fermi gas. An exponential ramp of the scattering length balances the
effective expansion or compression and the effect of scatterings, so that
within the relaxation-time description one has an analytically
tractable family of fixed points for the normalized bulk pressure. The
expansion ramp leads to stable fixed points for all positive $\Kn$, whereas
the compression branch is stable only for $\Kn<3/2$. The collection of stable fixed
points constitutes the constant-$\Kn$ attractor.

An exact linearity between the inverse fixed-point values and $\Kn$ provides
a simple observable criterion for the hydrodynamic attractor. In a cold-atom
realization, this linearity can be revealed by the rescaled contact.
According to the constant-$\Kn$ attractor solutions, both the asymptotic
plateau ${\cal Z}_\sigma^*$ and the effective relaxation time of the rescaled
contact are expected to be inversely linearly proportional to $\Kn$. The
simultaneous observations of these two linear relations, 
would provide strong evidence for the constant-$\Kn$
hydrodynamic attractor. 


The protocol is designed to probe the attractor in cold atoms without 
tracking the full evolution history, but rather through either the early-time transient evolution or 
the long-time asymptotics, for given values of $\Kn\propto H/T$, 
controlled independently by the ramp rate and temperature. Despite its simplicity, 
the protocol relies on the validity of linear response, under which the 
relaxation-type equation for the bulk pressure applies. 
In principle, nonlinear response can introduce higher-order corrections 
that may modify the predicted attractor behavior~\cite{Mazeliauskas:2025jyi}. 
However, these corrections are expected to be suppressed for a sufficiently small ramp rate $H$. 
Importantly, the weak driving 
also suppresses the work-induced change 
in the energy density and hence the temperature variation, supporting the approximately 
constant-temperature assumption. 
A large Knudsen number can nevertheless be achieved by lowering the temperature above 
the superfluid transition while keeping $H$ 
small. The experimentally accessible ranges of $H$ and $T$ will of course 
depend on the effect of heating accumulation, the validity of the near-unitary scaling assumptions, 
and the applicability of the linear-response description.

{\it Acknowledgements.}--
This study is supported in part by the National Natural Science Foundation of
China (NSFC) through Grant No. 12375133 and 12347106.
The author acknowledges that AI assistance was used to improve the readability 
of the draft at certain points.

\bibliography{references}
\end{document}